# From Perfect to Divergent Polarization Conversion in Parity-Duality-Symmetric Metasurfaces

Yang Zhang[1], Muxuan Yang[1], Jie Luo[1,*]

[1]School of Physical Science and Technology, Soochow University, Suzhou 215006, China

*Correspondence: luojie@suda.edu.cn

## Abstract

Polarization, a fundamental degree of freedom of light, plays a central role in photonics. Yet achieving perfect polarization conversion through intrinsic symmetry constraints, rather than relying solely on extensive structural optimization, remains challenging. Here, we demonstrate that parity-duality-symmetric metasurfaces provide a symmetry-based platform for polarization conversion spanning from perfect to divergent. We show analytically and illustrate geometrically that combined parity and duality symmetry strictly forbids co-polarized reflection. Meanwhile, quasi-bound states in the continuum enhance the cross-polarized reflectance to unity, enabling perfect polarization conversion, and, in the non-Hermitian regime, drive it to diverge at the lasing threshold, giving rise to polarization-selective lasing. Our findings open avenues for symmetry-based polarization control and offer prospects for applications in non-Hermitian photonics.

Polarization is a fundamental degree of freedom of light and plays an important role in optical communication, imaging, sensing, and information processing [1]. Precise control of polarization is therefore essential for advanced photonic devices. Metasurfaces, composed of subwavelength electromagnetic meta-atoms, provide a compact and versatile platform for polarization control [2-15]. Conventional approaches typically rely on tailoring the geometry and electromagnetic response of individual meta-atoms to achieve desired polarization functionalities, often involving extensive structural optimization [9].

Symmetry provides a means of imposing fundamental selection rules on electromagnetic scattering, thereby constraining the allowed polarization channels [16-26]. In particular, electromagnetic duality, which interchanges electric and magnetic fields, is closely related to the conservation of optical helicity, a quantity associated with the handedness of light [16-18]. In duality-symmetric systems, helicity conservation constrains the coupling between polarization channels, giving rise to distinctive scattering properties [16-18]. Building on this principle, recent studies have explored the interplay between electromagnetic duality and spatial symmetries to impose additional constraints on polarization of scattering [21-26]. Notably, parity-time-reversal-duality symmetry [22, 23, 27-31], which combines spatial parity, time reversal, and electromagnetic duality, has been shown to enforce polarization inversion in backscattering, whereby the polarization of the backscattered field is related to that of the incident field by a mirror transformation [23]. For specific incident linear polarizations, this constraint prohibits co-polarized backscattering, leaving only the cross-polarized component. Nevertheless, forbidding an unwanted polarization channel does not necessarily guarantee efficient conversion into the desired one. In particular, translating such symmetry-enforced scattering constraints into metasurface designs capable of achieving perfect polarization conversion remains an important challenge.

In this work, we demonstrate that parity-duality (PD)-symmetric metasurfaces provide a symmetry-based platform for achieving perfect and even divergent polarization conversion. The joint PD symmetry strictly enforces purely cross-polarized reflection, fundamentally constraining the reflected field to the polarization orthogonal to the incident linear polarization. By exciting quasi-bound states in the continuum (quasi-BICs), the metasurface can achieve unit reflectance, enabling complete conversion of incident linearly polarized light into its orthogonal polarization state. Remarkably, in the non-Hermitian regime, the cross-polarized reflectance diverges at the lasing threshold while co-polarized reflection remains strictly forbidden, giving rise to polarization-selective lasing. Our findings establish a symmetry-based approach for advanced polarization control.

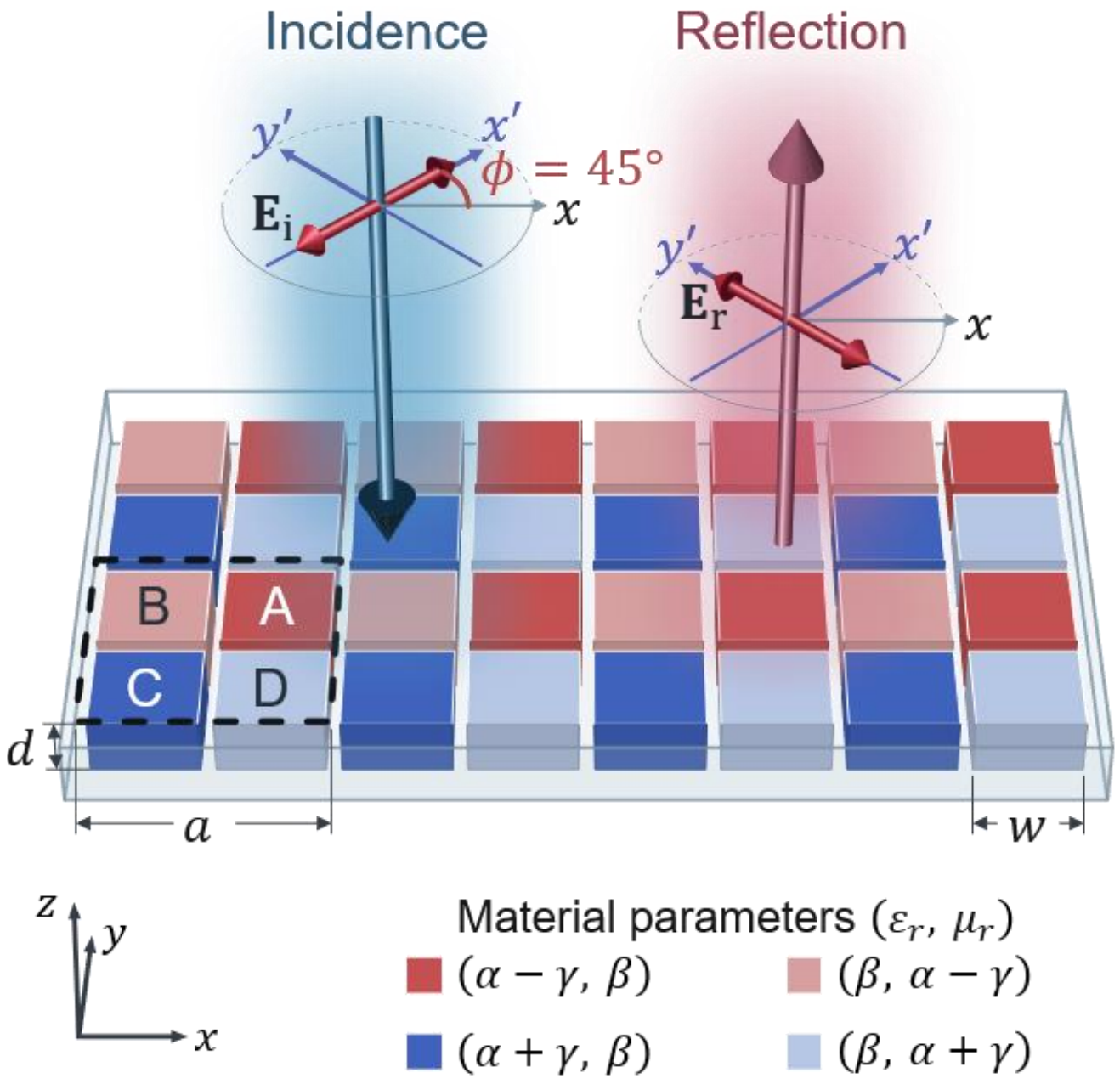

**FIG. 1.** Schematic of a PD-symmetric metasurface consisting of a square array of unit cells, each comprising four cuboidal meta-atoms with the parameters indicated below. Meta-atoms A and B, as well as C and D, form electromagnetic dual pairs, with their permittivity and permeability interchanged. The incident and reflected waves propagate along $-z$ and $+z$, respectively, normal to the metasurface. The incident electric field $\mathbf{E}_\mathrm{i}$ is polarized along $x'$, which is rotated by $\phi = 45°$ from the $x$ axis. Upon reflection, the electric field $\mathbf{E}_\mathrm{r}$ is purely cross-polarized and oriented along $y'$, as enforced by PD symmetry.

Figure 1 illustrates the proposed PD-symmetric metasurface, which consists of a square array of unit cells with lattice constant $a$. Each unit cell contains four cuboidal meta-atoms, denoted as A-D, with square cross sections of side length $w$ and thickness $d$. Their relative permittivity and permeability are specified by $(\varepsilon_r, \mu_r) = (\alpha - \gamma, \beta)$ for meta-atom A, $(\beta, \alpha - \gamma)$ for B, $(\alpha + \gamma, \beta)$ for C, and $(\beta, \alpha + \gamma)$ for D, where $\alpha$ and $\beta$ are real parameters and $\gamma$ may be complex. Meta-atoms A and B, as well as C and D, form electromagnetic dual pairs, with their permittivity and permeability interchanged. The parameter $\gamma$ controls both the material contrast and the spatial symmetry of the metasurface.

In particular, for $\gamma = 0$, meta-atoms A and C are identical, as are B and D, and the metasurface acquires mirror symmetry along the in-plane diagonal. For any $\gamma$, the arrangement and material parameters ensure that the metasurface remains invariant under the combined transformation of electromagnetic duality and spatial parity, as we demonstrate in Fig. 2.

We consider a normally incident plane wave propagating along the $-z$ direction, with its electric field $\mathbf{E}_{\mathrm{i}}$ polarized along $x'$, which is rotated by $\phi = 45^\circ$ from the $x$ axis (Fig. 1). The reflected wave propagates along $+z$, and its electric field $\mathbf{E}_{\mathrm{r}}$ is decomposed into components parallel and perpendicular to the incident polarization, corresponding to the $x'$- and $y'$-polarizations, respectively. As shown below, for incidence polarized along either $x'$ or $y'$, PD symmetry strictly forbids co-polarized reflection, allowing only cross-polarized reflection.

The reflection response is described by a scattering matrix $S$ in the linear $x'$- and $y'$-polarization basis:

$$\mathbf{b} = S\mathbf{a}, \tag{1}$$

where $S = \begin{pmatrix} r_{x'x'} & r_{x'y'} \\ r_{y'x'} & r_{y'y'} \end{pmatrix}$; $\mathbf{a} = (E_{\mathrm{i},x'}, E_{\mathrm{i},y'})^T$ and $\mathbf{b} = (E_{\mathrm{r},x'}, E_{\mathrm{r},y'})^T$ are the incident and reflected electric-field amplitude vectors, respectively; $r_{mn}$ denotes the reflection coefficient from incident $n$-polarization to reflected $m$-polarization, with $m, n \in \{x', y'\}$. For a reciprocal metasurface, Lorentz reciprocity gives $S^{\mathrm{T}} = S$, yielding $r_{x'y'} = r_{y'x'}$.

To derive the constraint imposed by PD symmetry, we first consider an electromagnetic duality transformation, which mixes the electric and magnetic fields according to [19]

$$\begin{pmatrix} \mathbf{E}' \\ Z_0\mathbf{H}' \end{pmatrix} = D(\varphi) \begin{pmatrix} \mathbf{E} \\ Z_0\mathbf{H} \end{pmatrix}, \tag{2}$$

where $D(\varphi) = \begin{pmatrix} \cos\varphi & -\sin\varphi \\ \sin\varphi & \cos\varphi \end{pmatrix}$; $\varphi$ is the transformation angle; $Z_0$ is the free-space impedance. The fields $\mathbf{E}, \mathbf{H}$ and $\mathbf{E}', \mathbf{H}'$ denote the electric and magnetic fields before and after the transformation, respectively. For a monochromatic plane wave, the duality transformation matrix $D(\varphi)$ induces a local geometric rotation of its transverse fields about the direction of energy flow along $\mathbf{E} \times \mathbf{H}$ [19]. In the transverse polarization basis, this rotation is represented by a rotation matrix $R(\varphi)$ or $R(-\varphi)$, depending on the propagation direction, where $R(\varphi) = \begin{pmatrix} \cos\varphi & -\sin\varphi \\ \sin\varphi & \cos\varphi \end{pmatrix}$. Accordingly, the incident and reflected waves, which propagate in opposite directions, transform according to $R(\varphi)$ and $R(-\varphi)$, respectively.

For $\varphi = \pi/2$, the duality transformation interchanges the electric and magnetic fields of incidence according to $(\mathbf{E}, Z_0\mathbf{H})^{\mathrm{T}} \rightarrow (-Z_0\mathbf{H}, \mathbf{E})^{\mathrm{T}}$. To preserve the form of Maxwell’s equations under this transformation, the constitutive parameters must simultaneously undergo the interchange $(\varepsilon_r,\ \mu_r) \rightarrow (\mu_r,\ \varepsilon_r)$ [19]. Consequently, the duality transformation exchanges the members of each dual pair, transforming the original unit cell in Fig. 2(a) into the configuration shown in Fig. 2(b). The incident and reflected amplitude vectors transform as

$$\mathbf{a}^{\mathrm{D}} = R(\pi/2)\mathbf{a} = \begin{pmatrix} 0 & -1 \\ 1 & 0 \end{pmatrix}\mathbf{a}, \tag{3}$$

$$\mathbf{b}^{\mathrm{D}} = R(-\pi/2)\mathbf{b} = \begin{pmatrix} 0 & 1 \\ -1 & 0 \end{pmatrix}\mathbf{b}. \tag{4}$$

We next apply a spatial-parity transformation $P$, defined by the coordinate transformation $(x,\ y) \rightarrow (-x,\ y)$ in the $xy$ plane. In the rotated $x'$- and $y'$-polarization basis, this transformation is represented by $P = \begin{pmatrix} 0 & 1 \\ 1 & 0 \end{pmatrix}$. The parity operation restores the material arrangement to its original configuration [Fig. 2(c)]. Thus, the combined $PD$ transformation leaves the metasurface invariant. The incident and reflected amplitude vectors become

$$\mathbf{a}^{\mathrm{PD}} = PR(\pi/2)\mathbf{a} = \begin{pmatrix} 1 & 0 \\ 0 & -1 \end{pmatrix}\mathbf{a}, \tag{5}$$

$$\mathbf{b}^{\mathrm{PD}} = PR(-\pi/2)\mathbf{b} = \begin{pmatrix} -1 & 0 \\ 0 & 1 \end{pmatrix}\mathbf{b}. \tag{6}$$

Because the combined $PD$ transformation leaves the metasurface invariant, the transformed incident and reflected fields must obey the same scattering relation,

$$\mathbf{b}^{\mathrm{PD}} = S\mathbf{a}^{\mathrm{PD}}. \tag{7}$$

Substituting Eqs. (5) and (6) into Eq. (7), and using $\mathbf{b} = S\mathbf{a}$, we obtain

$$[PR(\pi/2)]S + S[PR(\pi/2)] = 0. \tag{8}$$

This anticommutation relation requires both diagonal elements of $S$ to vanish, i.e., $r_{x'x'} = r_{y'y'} = 0$. Together with the reciprocity condition $r_{x'y'} = r_{y'x'}$, it yields

$$S = r_{x'y'}\begin{pmatrix} 0 & 1 \\ 1 & 0 \end{pmatrix}. \tag{9}$$

Thus, PD symmetry strictly prohibits co-polarized reflection and permits only cross-polarized reflection for incidence in either basis polarization (i.e., $x'$- or $y'$-polarization). Although symmetry determines the allowed polarization channel, it does not fix the magnitude of the cross-polarized reflection coefficient. Complete polarization conversion additionally requires $|r_{x'y'}| = 1$, which can be achieved by appropriately engineering the resonant response of the metasurface.

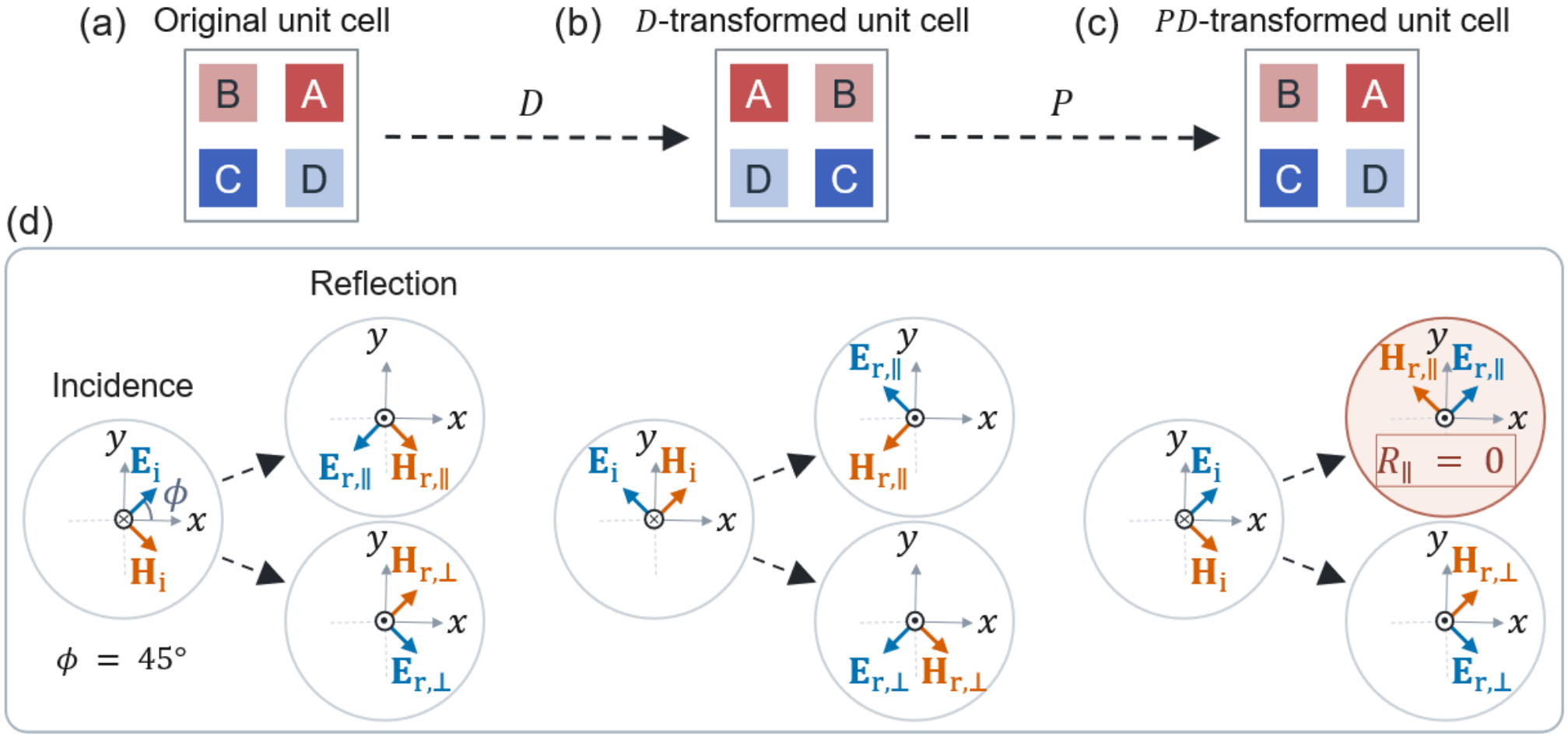

**FIG. 2.** Polarization selection rule under $PD$ transformation. (a) Original unit cell. (b) Unit cell after the duality transformation $D$. (c) Unit cell after the subsequent parity transformation $P$. (d) Transformation of electric and magnetic fields for $x'$-polarized incidence ($\phi = 45°$). The left, middle, and right panels correspond to the configurations in (a), (b), and (c), respectively. $\parallel$ and $\perp$ denote co- and cross-polarized components relative to the incident fields; $\otimes$ and $\odot$ indicate propagation along $-z$ and $+z$, respectively. The red circle marks the co-polarized reflection channel forbidden by PD symmetry, with $R_\parallel = 0$.

The prohibition of co-polarized reflection can be understood geometrically by examining the fields under the combined $PD$ transformation. Figure 2 illustrates the polarization selection rule for $x'$-polarized incidence ($\phi = 45°$). The $D$ transformation interchanges the dual-paired meta-atoms, mapping the original unit cell in Fig. 2(a) onto the configuration in Fig. 2(b). The subsequent $P$ transformation restores the original material arrangement [Fig. 2(c)]. Figure 2(d) illustrates how the electric and magnetic fields transform under these two successive operations for incidence and reflection according to Eqs. (3)-(6). Notably, the combined $PD$ transformation restores the incident fields ($\mathbf{E}_i$ and $\mathbf{H}_i$). Because both the metasurface and the incidence are invariant under the $PD$ transformation, the original and transformed fields must satisfy the same scattering relation. As shown in Fig. 2(d), the cross-polarized reflected fields ($\mathbf{E}_{r,\perp}$ and $\mathbf{H}_{r,\perp}$) remain unchanged under the $PD$ transformation, whereas the co-polarized reflected fields ($\mathbf{E}_{r,\parallel}$ and $\mathbf{H}_{r,\parallel}$) reverse sign, as indicated by the red circle. The latter fields can therefore be consistent with the same scattering relation only if they vanish. Consequently, the co-polarized reflectance is zero, i.e., $R_{\parallel} = 0$, consistent with Eq. (9). By contrast, PD symmetry permits cross-polarized reflection.

An analogous selection rule applies to transmission, for which PD symmetry permits only co-polarized transmission (see Supplemental Material [32]). The same selection rules hold for $y'$-polarized incidence. Thus, at normal incidence, PD symmetry allows only cross-polarized reflection and co-polarized transmission for $x'$- or $y'$-polarized incidence. However, these symmetry-imposed constraints determine the allowed polarization channels but do not fix their amplitudes. In our design, perfect polarization conversion, which requires all incident power to be converted into cross-polarized reflection, can be achieved by exploiting a quasi-BIC.

To demonstrate perfect polarization conversion in the proposed PD-symmetric metasurface, we investigate its reflection property under $x'$-polarized incidence. The material and structural parameters are fixed at $\alpha = 2$, $\beta = 4$, $w/a = 0.4$, and $d/a = 0.3$, while $\gamma$ and the normalized frequency $fa/c$ are varied, where $c$ is the speed of light in free space. Figure 3(a) presents the simulated reflectance spectra for $\gamma = 0.4$, obtained using the finite-element software COMSOL Multiphysics. As required by PD symmetry, the co-polarized reflectance $R_{\parallel}$ remains zero. By contrast, the cross-polarized reflectance $R_{\perp}$ exhibits a pronounced frequency dependence, reaching unity at points $\mathrm{P}_1$ ($fa/c = 0.6627$) and $\mathrm{P}_2$ ($fa/c = 0.6679$). At both points, the incident wave is completely reflected into the $y'$-polarized channel, yielding perfect polarization conversion. Because $R_{\parallel} = 0$, the polarization conversion ratio (PCR), defined as $\eta = R_{\perp}/(R_{\perp} + R_{\parallel})$, equals unity whenever $R_{\perp} \neq 0$ [Fig. 3(a), lower panel], confirming that PD symmetry fixes the polarization state of reflection.

Figure 3(b) further shows the field distributions at $\mathrm{P}_2$ as an example. The normalized electric-field component $\mathrm{Re}(E_x)/E_0$ indicates that the incident wave is almost completely reflected, with negligible transmission. Here, $E_0$ is the incident electric-field amplitude. The in-plane electric-field vectors extracted on the plane indicated by dashed lines in the field maps confirm that the incident and reflected fields are polarized along $x'$ and $y'$, respectively. Moreover, the pronounced field enhancement within the metasurface indicates strong resonances. These field distributions confirm perfect polarization conversion at $\mathrm{P}_2$: PD symmetry forbids co-polarized reflection, while the resonant response enhances the cross-polarized reflectance to unity.

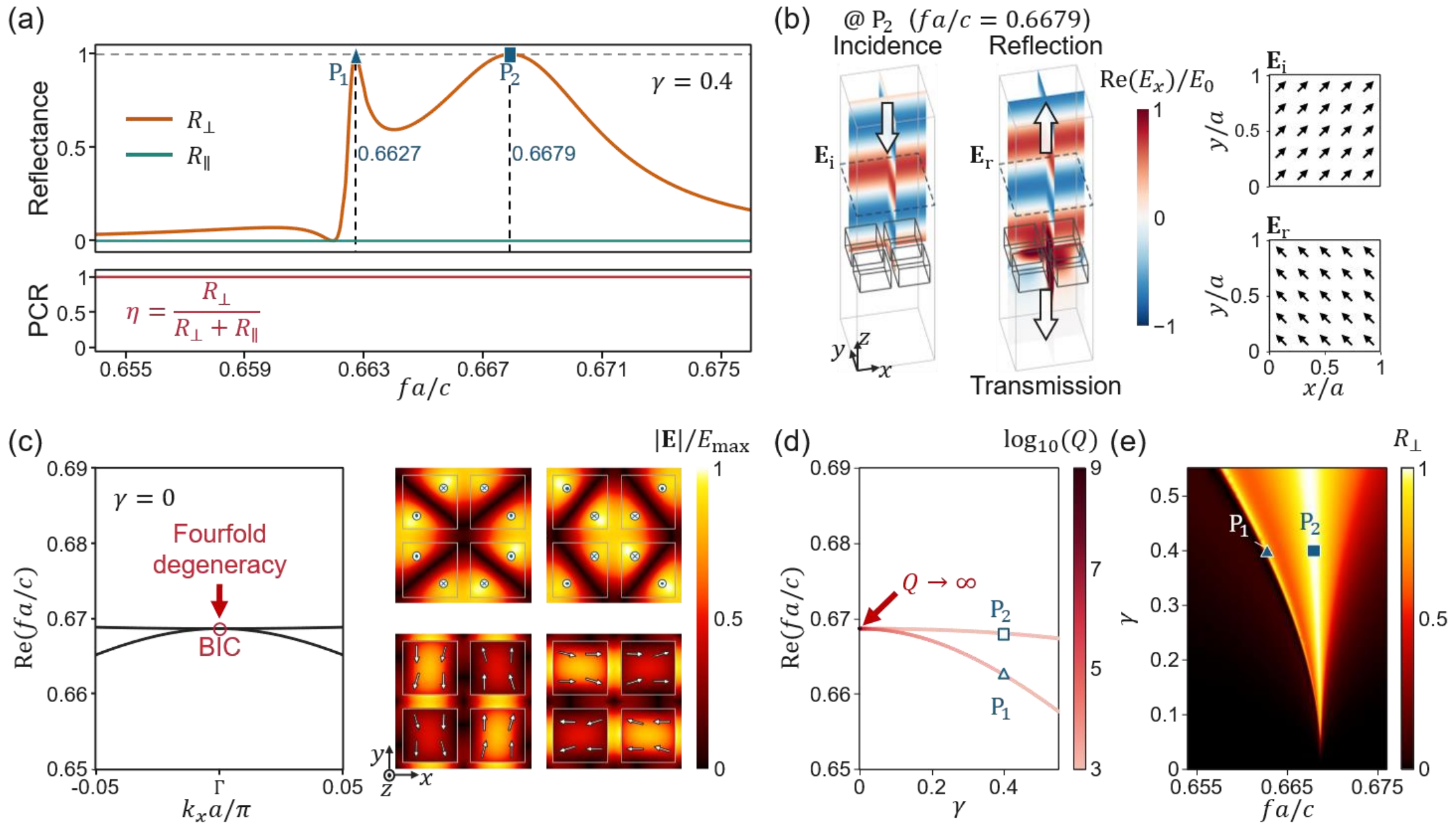

**FIG. 3.** Quasi-BIC-enabled perfect polarization conversion. (a) Simulated cross- and co-polarized reflectances, $R_\perp$ and $R_\parallel$, and PCR $\eta$, as functions of the normalized frequency $fa/c$ for a normally incident $x'$-polarized wave at $\gamma = 0.4$. $P_1$ and $P_2$ mark the perfect-reflection points. (b) Normalized electric-field distributions $\mathrm{Re}(E_x)/E_0$ for incidence (left), reflection, and transmission (middle) at $P_2$. Arrows in the right panels indicate the electric-field directions on the $xy$ plane indicated by the dashed lines in the corresponding field maps. (c) Photonic band structure of the metasurface along the $\Gamma X$ direction for $\gamma = 0$ (left) and electric-field profiles of the four degenerate modes at the $\Gamma$ point (right). Colors and arrows indicate normalized electric-field magnitude $|\mathbf{E}|/E_{\max}$, and its direction, respectively, on the $xy$ plane. (d) Real part of the normalized eigenfrequency, $\mathrm{Re}(fa/c)$, versus $\gamma$, with the color scale representing $\log_{10}(Q)$. (e) $R_\perp$ as a function of $fa/c$ and $\gamma$. Markers in (d) and (e) indicate $P_1$ and $P_2$. In (a)-(e), other parameters are $\alpha = 2$, $\beta = 4$, $w/a = 0.4$, and $d/a = 0.3$.

To clarify the physical origin of the resonance-associated perfect reflection, we first examine the photonic band structure for $\gamma = 0$. As shown in Fig. 3(c), the bands along the $\Gamma X$ direction exhibit a fourfold degeneracy at the $\Gamma$ point ($fa/c = 0.6687$), with the corresponding electric-field profiles shown in the right panel. At $\gamma = 0$, meta-atoms A and C are identical, as are B and D. Consequently, the structure with lattice constant $a$ can be viewed as a supercell composed of two equivalent smaller unit cells. The additional translational symmetry folds the guided modes of the smaller-period structure into the center of the Brillouin zone of the supercell [33, 34]. At the $\Gamma$ point, the folded modes exhibit field profiles that change sign under translation by one smaller unit cell [Fig. 3(c), right panel], whereas a normally incident plane wave remains invariant under the same translation. This symmetry mismatch prevents coupling between these modes and normally incident radiation, giving rise to symmetry-protected BICs [33, 34].

A nonzero $\gamma$ breaks this additional translational symmetry while preserving PD symmetry. The BICs can then couple to free-space radiation, acquire finite radiative linewidths, and evolve into quasi-BICs [33, 34]. As shown in Fig. 3(d), the fourfold degeneracy at $\gamma = 0$ splits into two doubly degenerate branches as $\gamma$ increases. The color scale represents $\log_{10}(Q)$, where $Q = \mathrm{Re}(f)/(2|\mathrm{Im}(f)|)$ is the quality factor. Notably, $Q$ diverges at $\gamma = 0$ and decreases as $\gamma$ increases, characterizing the transition from BICs to quasi-BICs. Figure 3(e) shows the cross-polarized reflectance $R_{\perp}$ as a function of $fa/c$ and $\gamma$, revealing two resonances associated with the quasi-BICs. At $\gamma = 0.4$, these resonances correspond to the perfect-reflection points $\mathrm{P}_1$ and $\mathrm{P}_2$, respectively, linking the quasi-BIC resonances to the unit-reflectance peaks in Fig. 3(a). We note that $R_{\parallel} = R_{\perp} = 0$ when $\gamma = 0$, because the mirror symmetry along $x'$ prohibits the polarization conversion. This can also be understood as a consequence of $C_4$ rotational symmetry combined with electromagnetic duality [19-21].

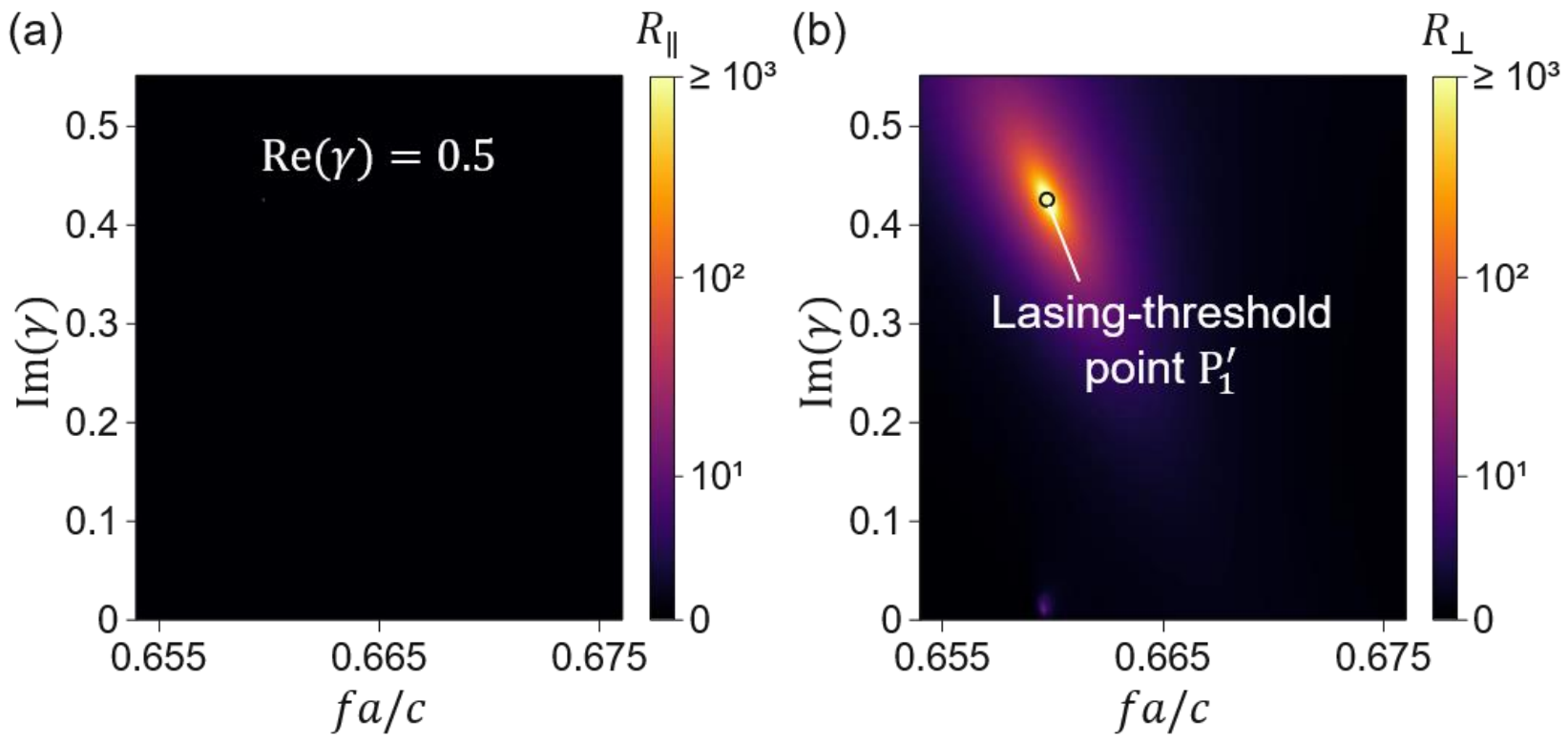

**FIG. 4.** Polarization-selective lasing. (a) $R_{\parallel}$ and (b) $R_{\perp}$ as functions of $fa/c$ and $\mathrm{Im}(\gamma)$ with fixed $\mathrm{Re}(\gamma) = 0.5$ for normally incident $x'$-polarized waves. The metasurface is identical to that in Fig. 3 except for $\gamma$. A lasing-threshold point $\mathrm{P}_1'$ is identified.

Remarkably, introducing non-Hermitian tuning enables the metasurface to extend beyond perfect polarization conversion to polarization-selective lasing. We investigate this regime by allowing $\gamma$ to become complex while preserving PD symmetry. Under the time dependence $\mathrm{e}^{-i\omega t}$, positive and negative imaginary parts of the permittivity or permeability correspond to loss and gain, respectively. Thus, for $\mathrm{Im}(\gamma) \neq 0$, two meta-atoms in each metasurface unit cell are lossy, whereas the other two provide gain. Figures 4(a) and 4(b) show the co- and cross-polarized reflectances, $R_{\parallel}$ and $R_{\perp}$, respectively, as functions of $fa/c$ and $\mathrm{Im}(\gamma)$ with fixed $\mathrm{Re}(\gamma) = 0.5$. As required by PD symmetry, $R_{\parallel}$ remains zero throughout the parameter space. In contrast, $R_{\perp}$ diverges at the lasing-threshold point $\mathrm{P}_1'$ with $\mathrm{Im}(\gamma) = 0.4244$ and $fa/c = 0.6598$, where the quasi-BIC evolving from the BIC at $\gamma = 0$ reaches the lasing threshold. This divergence arises from the strong localization of resonant fields in the gain meta-atoms, leading to substantial amplification (see Supplemental Material [32]). Similar lasing-threshold behavior has been reported in the broken phase of parity-time-symmetric systems [35-38]. These results demonstrate that PD symmetry maintains strict polarization selectivity in the non-Hermitian regime, while the interplay of loss and gain can drive the cross-polarized reflectance to diverge, thereby extending symmetry-based polarization control from perfect conversion to polarization-selective lasing.

Together, these results reveal the complementary roles of PD symmetry and quasi-BICs. PD symmetry strictly prohibits co-polarized reflection, thereby fixing the polarization state of reflection while leaving the magnitude of cross-polarized component unconstrained. Meanwhile, quasi-BICs provide the resonant enhancement needed to achieve unit cross-polarized reflectance and, in the non-Hermitian regime, drive it to diverge at the lasing threshold. By tuning $\gamma$, the resonant response can be continuously modified without compromising the PD-symmetry-imposed polarization constraint, enabling PD-symmetric metasurfaces to support polarization conversion spanning from perfect to divergent.

In conclusion, we have demonstrated perfect polarization conversion and polarization-selective lasing in PD-symmetric metasurfaces. The joint PD symmetry strictly forbids co-polarized reflection, while quasi-BICs enhance the cross-polarized reflectance to unity, enabling perfect polarization conversion. In the non-Hermitian regime, the cross-polarized reflectance diverges at the lasing threshold, extending symmetry-enforced polarization control beyond perfect conversion. Our findings establish a symmetry-based approach to advanced polarization control and offer prospects for applications in non-Hermitian photonics.

## Acknowledgments

This work was supported by the National Natural Science Foundation of China (Grants Nos. 12674394, 12374293), the Natural Science Foundation of Jiangsu Province (Grant No. BK20221354).

**Data availability.** Data underlying the results presented in this paper are not publicly available at this time but may be obtained from the authors upon reasonable request.

**Disclosures.** The authors declare no conflicts of interest.

# Supplemental Material

# From Perfect to Divergent Polarization Conversion in Parity-Duality-Symmetric Metasurfaces

Yang Zhang[1], Muxuan Yang[1], Jie Luo[1,*]

[1]School of Physical Science and Technology, Soochow University, Suzhou 215006, China

*Correspondence: luojie@suda.edu.cn

# 1. PD-symmetry-imposed polarization selection rule for transmission

In the Main Text, we demonstrate that parity-duality (PD) symmetry imposes a selection rule on reflection, requiring the reflected field to be purely cross-polarized. Here, we show that PD symmetry imposes a complementary selection rule on transmission, allowing only co-polarized transmission.

Figure S1 illustrates the polarization selection rule for $x'$-polarized incidence ($\phi = 45°$). The $D$ transformation interchanges the dual-paired meta-atoms, taking the original unit cell in Fig. S1(a) to the configuration shown in Fig. S1(b). The subsequent $P$ transformation restores the original material arrangement [Fig. S1(c)]. Figure S1(d) illustrates how the electric and magnetic fields transform under these two successive operations for incidence and transmission. Notably, the combined $PD$ transformation restores the incident fields ($\mathbf{E}_\mathrm{i}$ and $\mathbf{H}_\mathrm{i}$). Because both the metasurface and the incident excitation are invariant under the $PD$ transformation, the transformed transmitted fields must obey the same scattering relation as the original fields.

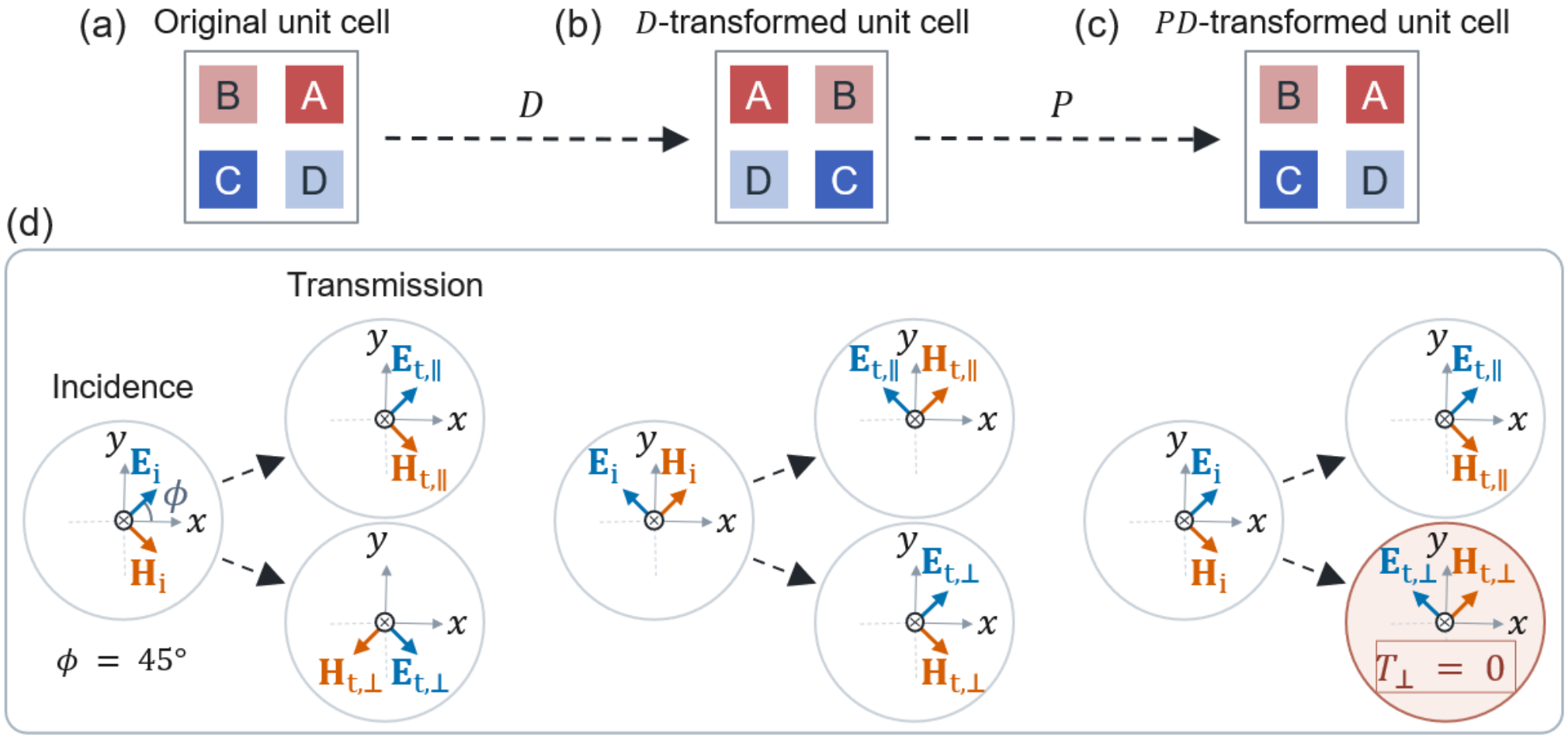

**Figure S1.** Polarization selection rule for transmission under $PD$ transformation. (a) Original unit cell. (b) Unit cell after the duality transformation $D$. (c) Unit cell after the subsequent parity transformation $P$. (d) Transformation of electric and magnetic fields for $x'$-polarized incidence ($\phi = 45°$). The left, middle, and right panels correspond to the configurations in (a), (b), and (c), respectively. $\parallel$ and $\perp$ denote co- and cross-polarized components relative to the incident fields; $\otimes$ and $\odot$ indicate propagation along $-z$ and $+z$, respectively. The red circle marks the cross-polarized transmission channel forbidden by PD symmetry, with $T_\perp = 0$.

As shown in Fig. S1(d), the co-polarized transmitted fields ($\mathbf{E}_{\mathrm{t},\parallel}$ and $\mathbf{H}_{\mathrm{t},\parallel}$) remain unchanged under the $PD$ transformation, whereas the cross-polarized fields ($\mathbf{E}_{\mathrm{t},\perp}$ and $\mathbf{H}_{\mathrm{t},\perp}$) reverse sign, as indicated by the red circle. Since the transformed and original fields must be consistent with the same scattering relation, the cross-polarized transmission can satisfy this invariance only if it vanishes. Consequently, the cross-polarized transmittance is zero, i.e., $T_\perp = 0$, whereas co-polarized transmission is allowed by PD symmetry.

This transmission selection rule complements the reflection selection rule established in the Main Text. The same rules hold for $y'$-polarized incidence: the reflected field is purely cross-polarized, whereas the transmitted field remains co-polarized. Thus, at normal incidence, PD symmetry permits only cross-polarized reflection and co-polarized transmission.

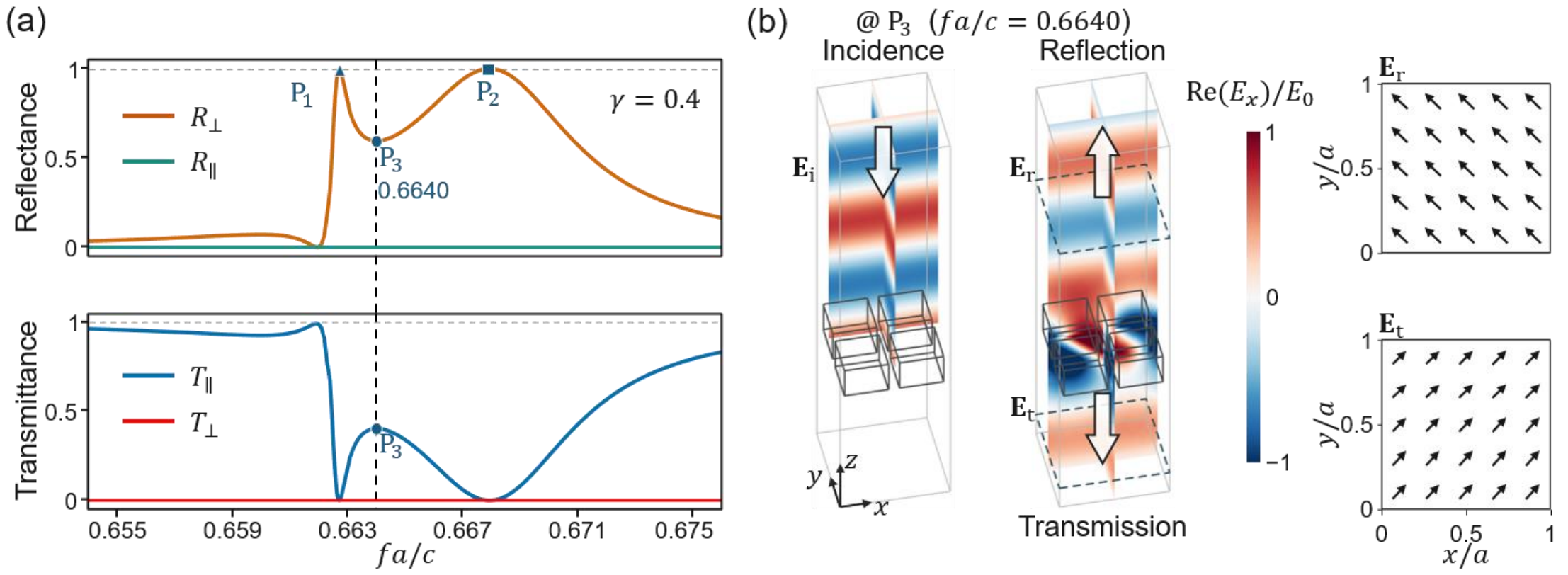

**Figure S2.** Polarization selection rules in reflection and transmission. (a) Simulated cross- and co-polarized reflectances $R_\perp$ and $R_\parallel$ (upper), and co- and cross-polarized transmittances $T_\parallel$ and $T_\perp$ (lower), as functions of the normalized frequency $fa/c$ for a normally incident $x'$-polarized wave. (b) Normalized electric-field distributions $\mathrm{Re}(E_x)/E_0$ for incidence (left), reflection, and transmission (middle) at $P_3$. Arrows in the right panels indicate the electric-field directions of the reflected and transmitted waves on the $xy$ plane indicated by the dashed lines in the corresponding field maps. The metasurface is identical to that in Fig. 3(a) of the Main Text.

To numerically verify these selection rules, we revisit the metasurface studied in Fig. 3(a) of the Main Text under $x'$-polarized incidence. Figure S2(a) shows the reflectances ($R_\parallel$ and $R_\perp$, upper panel) and transmittances ($T_\parallel$ and $T_\perp$, lower panel) as functions of the normalized frequency $fa/c$. As required by PD symmetry, the co-polarized reflectance $R_\parallel$ and cross-polarized transmittance $T_\perp$ remain zero. By contrast, the cross-polarized reflectance $R_\perp$ and co-polarized transmittance $T_\parallel$ exhibit a pronounced frequency dependence, with $R_\perp = 1$ at points $P_1$ ($fa/c = 0.6627$) and $P_2$ ($fa/c = 0.6679$), as discussed in the Main Text. To illustrate the polarization state of the transmitted field, we select an intermediate frequency point $\mathrm{P}_3$ between these two perfect-reflection points.

Figure S2(b) shows the field distributions at $\mathrm{P}_3$. The normalized electric-field component $\mathrm{Re}(E_x)/E_0$ indicates that the incident wave is partially reflected and partially transmitted through the metasurface. The in-plane electric-field vectors extracted on the plane indicated by dashed lines in the field maps confirm that the reflected and transmitted fields are polarized along $y'$ and $x'$, respectively. These results numerically verify the polarization selection rules imposed by PD symmetry: only cross-polarized reflection and co-polarized transmission are allowed.

## 2. Divergent polarization conversion in non-Hermitian metasurfaces

In the Main Text, we demonstrate that non-Hermitian PD-symmetric metasurfaces can support divergent polarization conversion. Here, we further examine the field distributions at the lasing-threshold point $\mathrm{P}_1'$, marked in Fig. 4(b) of the Main Text, to clarify the underlying physical mechanism.

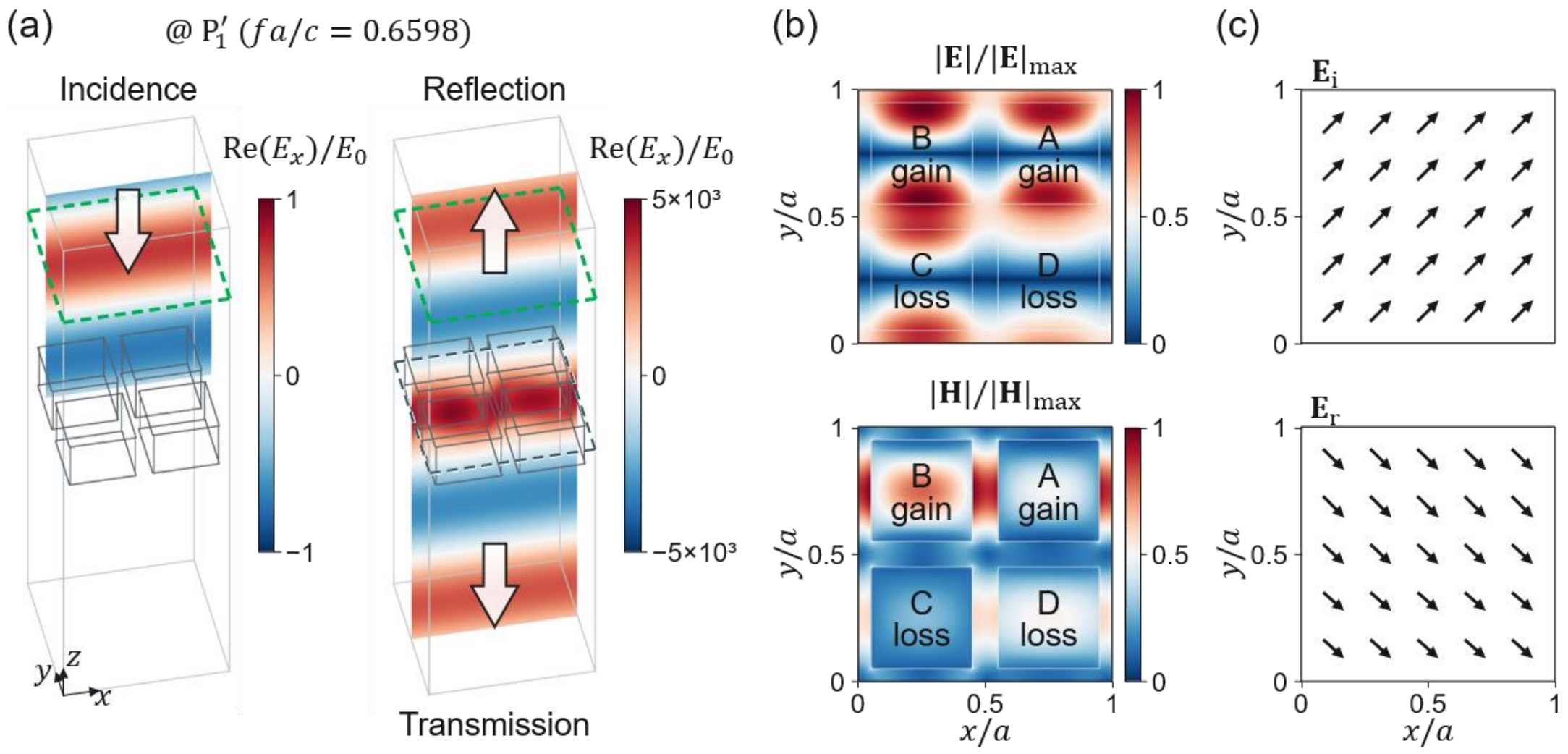

**Figure S3.** Field distributions at the lasing-threshold point $\mathrm{P}_1'$ marked in Fig. 4(b) of the Main Text. (a) Normalized electric-field component $\mathrm{Re}(E_x)/E_0$ for incidence (left), reflection, and transmission (right) at $\mathrm{P}_1'$ under normally incident $x'$-polarized plane wave. (b) Normalized electric-field amplitude $|\mathbf{E}|/|\mathbf{E}|_{\max}$ (upper) and magnetic-field amplitude $|\mathbf{H}|/|\mathbf{H}|_{\max}$ (lower) on the central $xy$ plane of the metasurface. (c) In-plane electric-field vectors of the incident wave $\mathbf{E}_{\mathrm{i}}$ (upper) and reflected wave $\mathbf{E}_{\mathrm{r}}$ (lower) on the $xy$ plane indicated by the green dashed lines in the corresponding field maps in (a).

Figure S3(a) shows the normalized electric-field distributions $\mathrm{Re}(E_x)/E_0$ for incidence

(left panel), reflection, and transmission (right panel) at $\mathrm{P}_1'$. The reflected and transmitted fields are amplified by three orders of magnitude relative to the incident field, providing clear evidence of lasing behavior. This dramatic amplification originates from the strong localization of resonant fields within the gain meta-atoms (meta-atoms A and B), as further shown by the normalized electric-field amplitude $|\mathbf{E}|/|\mathbf{E}|_{\mathrm{max}}$ (upper panel) and magnetic-field amplitude $|\mathbf{H}|/|\mathbf{H}|_{\mathrm{max}}$ (lower panel) on the central $xy$ plane of the metasurface in Fig. S3(b). Figure S3(c) further shows the in-plane electric-field vectors of the incident wave $\mathbf{E}_{\mathrm{i}}$ (upper panel) and reflected wave $\mathbf{E}_{\mathrm{r}}$ (lower panel), extracted on the $xy$ plane indicated by the green dashed lines in the corresponding field maps. The incident and reflected fields are polarized along $x'$ and $-y'$, respectively, confirming that the reflected wave is purely cross-polarized.

Together, these field distributions confirm that the proposed non-Hermitian PD-symmetric metasurface achieves divergent polarization conversion at the lasing-threshold point $\mathrm{P}_1'$, combining strong resonant amplification with symmetry-enforced polarization conversion.